\documentclass[aip, jcp, amsmath, amssymb, citeautoscript, reprint]{revtex4-2}
\usepackage{graphicx, float, xcolor, pgf}
\usepackage{physics, siunitx}
\usepackage[caption=false, justification=centerlast]{subfig}
\usepackage{subcaption}

\usepackage{hyperref}
\hypersetup{
    pdfauthor={Devansh Sharma and Amartya Bose},
    pdftitle={Generalized State-to-State Analysis: Going Beyond Diagonal System-Bath Couplings},
    colorlinks=true,
}

\allowdisplaybreaks

\begin{document}
\title{Generalized State-to-State Analysis: Going Beyond Diagonal System-Bath Couplings}
\author{Devansh Sharma}
\affiliation{Department of Chemical Sciences, Tata Institute of Fundamental Research, Mumbai 400005, India}
\author{Amartya Bose}
\email{amartya.bose@tifr.res.in}
\email{amartya.bose@gmail.com}
\affiliation{Department of Chemical Sciences, Tata Institute of Fundamental Research, Mumbai 400005, India}

\begin{abstract}
The state-to-state transport analysis framework based on flux analysis has become a useful framework for understanding routes of transport in quantum systems. A crucial limitation of the framework is the assumption that the system-environment couplings are encoded through diagonal system operators. Handling of arbitrary basis proved to be challenging. We show that starting from the hierarchical equations of motion, we can derive a generalized state-to-state formalism that allows the analysis to be done in any arbitrary bases of choice. This generalized formalism reduces to the established method when the working basis diagonalizes all the system-environment coupling operators simultaneously. Additionally, in the general case, it gives us a way of defining a partition of the total flow between a ``system-driven'' and ``bath-driven'' components. The method is used to explore the transport in various excitonic and polaritonic systems. This generalized state-to-state formalism promises to be applicable to a variety of more complex dynamics.
\end{abstract}

\maketitle

\section{Introduction}\label{sec:intro}
Quantum transport is a ubiquitous process in physics and chemistry,
with wide-ranging application from exciton transport to charge
transport to singlet fission and a variety of other
phenomena. Simulations of such systems are essential for an in-depth
understanding of the process. However, such simulations are made
complicated by the large number of degrees of freedom that needs to be
incorporated. In addition to degrees of freedom involved directly in
the actual transport, the ro-vibrational nuclear motion of the
molecules and the solvent (or environment) also affect the transport,
typically providing a dissipative or decohering influence. Since the
complexity of quantum mechanical simulation techniques typically scale
exponentially with the dimensionality of the problem, this proves to
be infeasible. Consequently, semiclassical
methods~\cite{meyerClassicalAnalogElectronic1979,
  huoCommunicationPartialLinearized2011,
  leeSemiclassicalPathIntegral2016,
  mannouchPartiallyLinearizedSpinmapping2020,
  taoSemiclassicalDescriptionElectronic2010} are typically used on the
problem with the full dimensionality.

Quantum mechanical approaches can be applied if the reduced density
matrix (RDM) corresponding to the system alone is tracked, making the
dynamics of the system non-Markovian. The most commonly used
approximate RDM-based approach is possibly the perturbative and
Markovian Bloch-Redfield master
equation~\cite{blochGeneralizedTheoryRelaxation1957,
  redfieldTheoryRelaxationProcesses1957}. The hallmark methods for
numerically exact simulations of the non-Markovian dynamics of the
system RDM are typically based on Feynman's path integral approach and
uses the Feynman-Vernon influence
functional~\cite{feynmanTheoryGeneralQuantum1963}, and can be
classified as being related to the quasi-adiabatic propagator path
integral (QuAPI) method~\cite{makriTensorPropagatorIterativeI1995,
  makriTensorPropagatorIterativeII1995,
  makriNumericalPathIntegral1995} or the hierarchical equations of
motion (HEOM) method~\cite{tanimuraTimeEvolutionQuantum1989,
  ishizakiQuantumDynamicsSystem2005,
  tanimuraNumericallyExactApproach2020}.

Historically, the simulations have usually tracked the population
dynamics of the system. However, being able to understand and elucidate the
routes of transport taken by the quantum ``particle'' can provide mechanistic
understanding of processes involved in the system. A systematic way of
disentangling this information from time-evolving RDM was provided by Makri
\textit{et al.}~\cite{daniCoherenceMapsFlow2023} and one of
us~\cite{boseImpactSolventStatetoState2023, boseImpactSpatialInhomogeneity2023}
relating the state-to-state rate of flow of population to a product of the
Hamiltonian coupling element between the states and the imaginary part
of the corresponding coherence of the RDM. Furthermore, we have generalized the
framework of state-to-state analysis to make it applicable to systems involving
empirical processes, taking it beyond a simple coherence-based
theory~\cite{sharmaNonHermitianStatetoStateAnalysis2025,
sharmaRoutesTransportPath2026}. Empirical losses can often be incorporated in
terms of on-site non-Hermiticity of the system Hamiltonian. The question of
routes of transport can be addressed using our non-Hermitian state-to-state
analysis~\cite{sharmaNonHermitianStatetoStateAnalysis2025}, yielding
site-specific losses and emergent time-scales. A far greater variety of
empirical processes, including incoherent pumping processes and spin dephasing
among others, can be incorporated using the Lindblad master
equation~\cite{goriniCompletelyPositiveDynamical1976,
lindbladGeneratorsQuantumDynamical1976}. Using our path integral Lindblad
dynamics~\cite{boseIncorporationEmpiricalGain2024} it is possible to treat these
Lindblad channels in parallel to the full non-Markovian influence functional of
the thermal environment. We have also recently, extended the state-to-state
analysis to provide mechanistic understanding of routes of transport in these
cases~\cite{sharmaRoutesTransportPath2026}, enabling the study of emergence of
excitonic currents in molecular aggregates.

While these efforts in the recent past have successfully enlarged the
scope of questions being asked of the dynamical simulations, and done
so in a simulation method agnostic manner, one limitation still 
remains. The derivations of all the state-to-state analysis approaches
presume that the baths are coupled to diagonal system operators. In
other words, all the thermal baths interact with the system through commuting
operators, and the basis we are working with, simultaneously diagonalizes these
operators. There are several cases when nuclear motion, in addition to changing
the on-site energies, can also change the intermonomeric couplings. The
framework will not be applicable in such cases. Another crucial example is that
the state-to-state analysis cannot elucidate the bath-driven transport between
system eigenstates.

The present manuscript develops an infrastructure that lifts this limitation
enabling the state-to-state analysis to be done in any arbitrary basis. We
demonstrate that the current development also reduces to the old state-to-state
formalism whenever the baths are diagonal. In Sec.~\ref{sec:method}, we motivate
and derive this method. We recount the limitations of the standard
state-to-state method in Sec.~\ref{sec:limitation}, and then derive the general
approach from a different starting point in Sec.~\ref{sec:general-state2state}.
Model excitonic and polaritonic systems have been used in
Sec.~\ref{sec:num_example} to elucidate the new method. Finally, some concluding
remarks and future outlook are presented in Sec.~\ref{sec:conclusion}. 

\section{Method}\label{sec:method}
\subsection{Limitation of Standard State-to-State Analysis}\label{sec:limitation}
The state-to-state analysis~\cite{daniCoherenceMapsFlow2023,
boseImpactSolventStatetoState2023} stems from
a partitioning of total population flux. This has also been highlighted in
Refs.~\citenum{sharmaNonHermitianStatetoStateAnalysis2025,
sharmaRoutesTransportPath2026}. Consider a system-bath Hamiltonian $H =
H_0\otimes\mathbb{I}_\text{bath} + \mathbb{I}\otimes H_\text{bath} + S\otimes
B$, where $H_0$, $H_\text{bath}$, $S$, and $B$ are the system Hamiltonian, the
bath Hamiltonian, and the system and bath operators that mediate the coupling.
Then the time-derivative of the full density matrix is given as $\dot\rho(t) =
-\frac{i}{\hbar}\comm{H}{\rho(t)}$. The population flux would come from the
diagonal terms of the time-derivative of the reduced density matrix. Using a
product operator expansion of the density matrix $\rho(t) = \sum_{\alpha}
X_\alpha(t)\otimes Y_\alpha(t)$, one can start to simplify the commutators. As
one particular example, we consider the equation of motion coming from a generic Hamiltonian
term, $H_{UV}=U_S\otimes V_B$, where, we have
\begin{widetext}
\begin{align}
\Tr_\text{bath}\comm{U_S\otimes V_B}{\rho(t)} &= \sum_\alpha\Tr_\text{bath}\comm{U_S\otimes V_B}{X_\alpha(t)\otimes Y_\alpha(t)} \nonumber\\
&= \sum_\alpha \Tr_\text{bath}\left(U_S X_\alpha(t) \otimes V_B Y_\alpha(t) - X_\alpha(t) U_S \otimes Y_\alpha(t) V_B\right)\nonumber\\
&= \sum_\alpha \comm{U_S}{X_\alpha(t)} \Tr(V_B Y_\alpha(t))\nonumber\\
&= \comm{U_S}{\Tr_\text{bath}\left\{(\mathbb{I}_\text{sys}\otimes V_B)\rho(t)\right\}}
\end{align}
\end{widetext}
Now, if $V_B=\mathbb{I}_\text{bath}$, which is the case for the system term of
the Hamiltonian ($U_S=H_0$), this reduces to $\sum_\alpha\comm{H_0}{X_\alpha(t)} =
\comm{H_0}{\tilde\rho(t)}$, where $\tilde\rho(t)$ is the reduced density matrix.
If $U_S=\mathbb{I}_\text{sys}$ as in the pure bath part of the Hamiltonian ($V_B=H_\text{bath}$), the
commutator goes to zero. Using this, we can therefore express the
time-derivative of the reduced density matrix, and consequently the population flux as
\begin{align}
    \dot{\tilde\rho}(t) &= -\frac{i}{\hbar}\left(\comm{H_0}{\tilde\rho(t)} + \comm{S}{\Tr_\text{bath}\left\{(\mathbb{I}_\text{sys}\otimes B)\rho(t)\right\}}\right)\label{eq:generaleom}\\
    \therefore \mel{l}{\dot{\tilde\rho}(t)}{l} &= -\frac{i}{\hbar}\mel{l}{\comm{H_0}{\tilde\rho(t)}}{l}\nonumber\\
    &- \frac{i}{\hbar}\mel{l}{\comm{S}{\Tr_\text{bath}\left\{(\mathbb{I}_\text{sys}\otimes B)\rho(t)\right\}}}{l}\label{eq:popln-flux}
\end{align}

The original state-to-state analysis~\cite{daniCoherenceMapsFlow2023,
boseImpactSolventStatetoState2023} derives directly from
Eq.~\eqref{eq:popln-flux}. Assuming that the basis which we are considering
$\{\ket{l}\}$ diagonalizes the system-bath coupling operator, $S$, the second
term of Eq.~\eqref{eq:popln-flux} becomes zero, leaving behind
\begin{align}
    \mel{l}{\dot{\tilde\rho}(t)}{l} &= -\frac{2}{\hbar}\sum_r\mel{l}{H_0}{r}\Im\mel{l}{\tilde\rho(t)}{r}.\label{eq:statetostate}
\end{align}
Our later generalizations of the state-to-state analysis to handle empirical
processes through non-Hermitian
descriptions~\cite{sharmaNonHermitianStatetoStateAnalysis2025} and Lindblad
master equation~\cite{sharmaRoutesTransportPath2026} both have the same
underlying assumption about the system-bath coupling operator, and use this
fundamental property.

For non-commuting baths or cases where we want to understand transport in a
basis that does not diagonalize $S$, the second term of Eq.~\eqref{eq:popln-flux}
is non-zero. This however cannot be represented as a function of the reduced
density matrix. Consequently, the state-to-state approaches cannot be simply
generalized to such cases.

\subsection{Going Beyond the Diagonal System-Bath Couplings Limitation}\label{sec:general-state2state}

Lifting this limitation is the next important step towards a more general understanding of transport in open quantum systems. To this end, we consider a general open-system Hamiltonian comprising $N_{\text{bath}}$ independent baths:
\begin{align}
H &= H_0 + \sum_{b=1}^{N_{\text{bath}}} \left(H_{\text{bath}}^{(b)} + S_b\otimes B_b\right),
\label{eq:totalH}
\end{align}
where
\begin{align}
H_{\text{bath}}^{(b)} &= \sum_j\frac{p_{bj}^2}{2} + \frac{1}{2}\omega_{bj}^2 x_{bj}^2,
\label{eq:bathH}
\end{align}
and
\begin{align}
B_b &= \sum_j c_{bj} B_{bj}.
\label{eq:bathop}
\end{align}
Here, the $j$th mode of the $b$th bath has frequency $\omega_{bj}$ and couples to the system through the operator $B_{bj}$ with coupling strength $c_{bj}$. The distribution of bath-mode frequencies and coupling strengths is characterized by the spectral density $J_b(\omega)$, which is related to the Fourier transform of the bath correlation function $C_b(t) = \expval{B_b(t) B_b(0)}$.

The bath correlation function can often be expressed, either exactly or approximately, as a sum of exponentials:
\begin{align}
C_b(t) &= \sum_{m=1}^M \kappa_{bm} \exp(-\nu_{bm}t),
\label{eq:correlation}
\end{align}
where $\kappa_{bm}$ and $\nu_{bm}$ are, respectively, the coefficient and (potentially complex-valued) decay rate associated with the $m$th exponential term. For Drude--Lorentz spectral densities, commonly used Matsubara~\cite{tanimuraNonpertubativeExpansionBath1990,ishizakiQuantumDynamicsSystem2005} and Padé~\cite{yanPadeDecomposition2010,yanPadeSpectrumDecomposition2011} decompositions yield real-valued decay rates. More general spectral densities can give rise to complex-valued rates. In addition to these established decomposition schemes, barycentric rational approximations based on the AAA algorithm~\cite{nakatsukaAAA2018,nakatsukaMinimaxApproximation2020,takahashiBathCorrelationDecomposition2024} have recently been employed to obtain exponential representations of bath correlation functions.

Given such an exponential decomposition, the Hierarchical Equations of Motion (HEOM)~\cite{tanimuraTimeEvolutionQuantum1989,ishizakiQuantumDynamicsSystem2005,tanimuraNumericallyExactApproach2020}, including the Ishizaki--Tanimura terminator~\cite{ishizakiQuantumDynamicsSystem2005}, provide a closed set of equations of motion for auxiliary density operators (ADOs) indexed by a multi-index $\mathbf{n}$:
\begin{align}
\frac{\partial}{\partial t}\tilde\rho_{\mathbf{n}}(t)
&= -\frac{i}{\hbar}\comm{H_0}{\tilde\rho_{\mathbf{n}}(t)}
-\sum_{b=1}^{N_{\text{bath}}}\sum_{m=1}^M
n_{bm}\nu_{bm}\tilde\rho_{\mathbf{n}}(t)
-\Xi\tilde\rho_{\mathbf{n}}(t)
\nonumber\\
&\quad
-\frac{i}{\hbar}\sum_{b=1}^{N_{\text{bath}}}\sum_{m=1}^M
\comm{S_b}{\tilde\rho_{\mathbf{n}+\mathbf{e}_{bm}}(t)}
\nonumber\\
&\quad
-\frac{i}{\hbar}\sum_{b=1}^{N_{\text{bath}}}\sum_{m=1}^M
n_{bm}\left[
\kappa_{bm}S_b\tilde\rho_{\mathbf{n}-\mathbf{e}_{bm}}(t)
-\tilde \kappa_{bm}\tilde\rho_{\mathbf{n}-\mathbf{e}_{bm}}(t)S_b
\right].
\label{eq:heom}
\end{align}
The multi-index $\mathbf{n}$ collects the non-negative integer indices associated with each exponential term in the bath correlation functions:
\begin{align}
\mathbf{n} &= (n_{11},\ldots,n_{1M},\ldots,
n_{N_{\text{bath}}1},\ldots,n_{N_{\text{bath}}M}),\\
\mathbf{e}_{bm} &= (0,\ldots,0,1,0,\ldots,0),
\end{align}
where the unit entry in $\mathbf{e}_{bm}$ occupies the same position as $n_{bm}$
in $\mathbf{n}$. The tier of an ADO is defined as $|\mathbf{n}| =
\sum_{b=1}^{N_{\text{bath}}}\sum_{m=1}^M n_{bm}$ where $n_{bm}$ are non-negative
integers. The coefficients $\tilde \kappa_{bm}$ are defined through complex-conjugate
pairing of the exponential terms, such that $\tilde \kappa_{bm}= \kappa_{bp}^*$ when
$\nu_{bp}=\nu_{bm}^*$. While other ways of incorporating complex poles of the
spectral density exist, this form was recently used by one of us as a basis for
developing a quantum-classical extension of
HEOM~\cite{boseQuantumclassicalHierarchicalEquations2026}.

The operator $\tilde\rho_{\mathbf{n}}(t)$ is referred to as an ADO, with the
zeroth-tier ADO, $\tilde\rho_{\mathbf{0}}(t)$, corresponding to the physical
reduced density matrix of the system, $\tilde\rho(t)$. The higher-tier ADOs
encode system--bath correlations and are coupled to one another through the
hierarchy, allowing HEOM to capture non-Markovian effects. In particular,
setting $\mathbf{n}=\mathbf{0}$ in Eq.~\eqref{eq:heom} eliminates the terms
proportional to $n_{bm}$, yielding the equation of motion for the physical
reduced density matrix:
\begin{align}
\dot{\tilde{\rho}}_{\mathbf{0}}(t)
&= -\frac{i}{\hbar}\comm{H_0}{\tilde\rho_{\mathbf{0}}(t)}
-\Xi\tilde\rho_{\mathbf{0}}(t)
\nonumber\\
&\quad
-\frac{i}{\hbar}\sum_{b=1}^{N_{\text{bath}}}\sum_{m=1}^{M}
\comm{S_b}{\tilde\rho_{\mathbf{e}_{bm}}(t)}.
\label{eq:rhoS}
\end{align}
This equation makes explicit that the evolution of the reduced density matrix is governed by the system Hamiltonian, the terminator, and the first-tier ADOs. Here, $\Xi\equiv\sum_b\Delta_b\comm{S_b}{\comm{S_b}{\,.\,}}$ denotes the Ishizaki--Tanimura terminator~\cite{ishizakiQuantumDynamicsSystem2005}, which accounts for the contribution of the omitted terms in the bath-correlation expansion through the coefficient $\Delta_b$. In the limit of an exact, untruncated representation of the bath correlation function, the terminator correction vanishes.

We now use the zeroth-tier HEOM equation, Eq.~\eqref{eq:rhoS}, to derive a state-to-state decomposition of the population dynamics in an arbitrary orthonormal basis $\{\ket{l}\}$. We first consider an exact exponential representation of the bath correlation functions, for which the Ishizaki--Tanimura terminator vanishes. In this limit, the time derivative of the population of state $\ket{l}$ can be expressed as
\begin{align}
    \dot P_l(t)
    &= \mel{l}{\dot{\tilde\rho}(t)}{l} \nonumber\\
    &= \sum_r \left[
    \dot P^{(0)}_{l\leftarrow r}(t)
    + \sum_{b=1}^{N_\text{bath}}
    \dot P^{(b)}_{l\leftarrow r}(t)
    \right],
    \label{eq:dotP}
\end{align}
where the individual contributions are given by
\begin{align}
    \dot P^{(0)}_{l\leftarrow r}(t)
    &= -\frac{i}{\hbar}
    \left\{
    \mel{l}{H_0}{r}
    \mel{r}{\tilde\rho_\mathbf{0}(t)}{l}
    \right. \nonumber\\
    &\hspace{3em}
    -\left.
    \mel{l}{\tilde\rho_\mathbf{0}(t)}{r}
    \mel{r}{H_0}{l}
    \right\},
    \label{eq:flowS}\\
    \dot P^{(b)}_{l\leftarrow r}(t)
    &= -\frac{i}{\hbar}\sum_{m=1}^M
    \left\{
    \mel{l}{S_b}{r}
    \mel{r}{\tilde\rho_{\mathbf{e}_{bm}}(t)}{l}
    \right. \nonumber\\
    &\hspace{4em}
    -\left.
    \mel{l}{\tilde\rho_{\mathbf{e}_{bm}}(t)}{r}
    \mel{r}{S_b}{l}
    \right\}.
    \label{eq:flowb}
\end{align}
Here, we define a particular partitioning of the instantaneous flow from $r$ to
$l$ between two terms, (1) $\dot P^{(0)}_{l\leftarrow r}(t)$ which we call the
``system-driven flow'' and (2) $\dot P^{(b)}_{l\leftarrow r}(t)$ which we call
the flow driven by the $b$th bath. The corresponding time-integrated quantities,
\begin{align}
    P^{(0)}_{l\leftarrow r}(t)
    &= \int_0^t \dot P^{(0)}_{l\leftarrow r}(\tau)\,d\tau,\label{eq:s2sSys}\\
    P^{(b)}_{l\leftarrow r}(t)
    &= \int_0^t \dot P^{(b)}_{l\leftarrow r}(\tau)\,d\tau,\label{eq:s2sBath}
\end{align}
represent the cumulative population transferred from $\ket{r}$ to $\ket{l}$
driven by the system Hamiltonian and bath $b$, respectively. It should be
clarified at this stage that the partitioning that we have defined does not
intend to imply that the system-driven flow is not affected by the baths
present or that the bath-driven flow is not affected by the system
Hamiltonian. To understand the source of the labels, notice that if the system
Hamiltonian, $H_0$ does not couple two system sites, $\ket{l}$ and $\ket{r}$,
then both $P^{(0)}_{l\leftarrow r}(t)=0$ and $P^{(0)}_{r\leftarrow l}(t)=0$.
This means that the system coupling plays a critical role in these flows.
Moreover if this coupling is non-zero, then the bath effects are also taken into
account through the coherence terms in Eq.~\eqref{eq:flowS}. Thus these terms
are defined as those constituting the system-driven flows. Similarly, for the
bath-driven flow, notice that if a bath coupling operator $S_b$ does not couple
two sites, there cannot be flow between them through Eq.~\eqref{eq:flowb},
leading to the name ``bath-driven flow.''

The decomposition in Eqs.~\eqref{eq:flowS} and~\eqref{eq:flowb} is exact when
the bath correlation functions are represented by an infinite exponential
series, for which the terminator, $\Xi$, vanishes. For a finite exponential
expansion, one needs to include the terminator for proper convergence of
dynamics. Consequently, it should also be incorporated in the state-to-state
flow equations. In light of this requirement, Eq.~\eqref{eq:rhoS} can be
decomposed as follows to give a modified $\dot P_{l\leftarrow r}^{(b)}(t)$ term
in Eq.~\eqref{eq:flowb},
\begin{align}
    \dot P^{(b)}_{l\leftarrow r}(t)
    &= -\frac{i}{\hbar}\sum_{m=1}^M
    \left\{
    \mel{l}{S_b}{r}
    \mel{r}{\tilde\rho_{\mathbf{e}_{bm}}(t)}{l}
    \right. \nonumber\\
    &\hspace{4em}
    -\left.
    \mel{l}{\tilde\rho_{\mathbf{e}_{bm}}(t)}{r}
    \mel{r}{S_b}{l}
    \right\}\nonumber\\
    &\hspace{1em}- \Delta_b \{\mel{l}{S_b}{r}\mel{r}{T_b(t)}{l}\nonumber\\
    &\hspace{4em}-\mel{l}{T_b(t)}{r}\mel{r}{S_b}{l}\},\label{eq:flowterm}
\end{align}
where $T_b(t)=\comm{S_b}{\tilde\rho_\mathbf{0}(t)}$ enables the proper inclusion
of the terminator.

An important property of the decomposition is that the instantaneous pairwise
flows are antisymmetric:
\begin{align}
    \dot P^{(0)}_{l\leftarrow r}(t)
    &= -\dot P^{(0)}_{r\leftarrow l}(t),\\
    \dot P^{(b)}_{l\leftarrow r}(t)
    &= -\dot P^{(b)}_{r\leftarrow l}(t).
\end{align}
Consequently, the corresponding integrated flows are also antisymmetric, and there are no self-flows:
\begin{align}
    \dot P^{(0)}_{l\leftarrow l}(t)
    &= \dot P^{(b)}_{l\leftarrow l}(t)=0.
\end{align}
These properties ensure that each contribution describes population transfer between pairs of distinct states, with population gained by one state being lost by the other. The total population is therefore conserved by each contribution separately.

The decomposition also recovers useful limiting cases. If the chosen basis $\{\ket{l}\}$ simultaneously diagonalizes all system--bath coupling operators $S_b$, then $\dot P^{(b)}_{l\leftarrow r}(t)=0$ for every bath and every pair of distinct states. Equation~\ref{eq:dotP} consequently reduces to the original state-to-state expression, Eq.~\eqref{eq:statetostate}. Conversely, if the chosen basis diagonalizes the system Hamiltonian $H_0$, then $\dot P^{(0)}_{l\leftarrow r}(t)=0$, and all inter-state population flows arise from the system--bath interactions. In this basis, the decomposition therefore provides a direct resolution of transport into contributions from the individual baths. More generally, when neither $H_0$ nor the coupling operators are simultaneously diagonal in the chosen basis, both system- and bath-mediated contributions can be nonzero. This establishes a state-to-state description of population dynamics in an arbitrary orthonormal basis, with the additional ability to identify the contributions of individual baths.

\section{Numerical Illustration}
\label{sec:num_example}

We demonstrate the generalized state-to-state analysis through a series of
excitonic and polaritonic examples. We begin with an excitonic dimer in
Section~\ref{sub:excitonic_dimer}, initialized in its bright excitonic state.
Although its site populations remain constant, the dynamics involve population
transfer between the excitonic eigenstates. We then consider a polaritonic dimer
in Section~\ref{sub:polaritonic_dimer}, analysing the state-to-state flows in
the site, exciton--cavity, and polaritonic bases. This example also illustrates
the decomposition of flows into system- and bath- driven contributions, as well
as the effect of cavity detuning. Finally, in
Section~\ref{sub:polaritonic_trimer}, we investigate a polaritonic trimer to
examine how the transport pathways depend on the sign of the intermolecular
coupling, distinguishing H- and J-type aggregates, and on the bath
reorganization energy.

The real-time open-system dynamics are simulated using the hierarchical
equations of motion (HEOM) framework~\cite{tanimuraTimeEvolutionQuantum1989,
ishizakiQuantumDynamicsSystem2005, tanimuraNumericallyExactApproach2020}, with
the calculations performed using QuTiP~\cite{johanssonQuTiPOpensourcePython2012,
johanssonQuTiP2Python2013}. We use Pad\'e
decomposition~\cite{yanPadeDecomposition2010, yanPadeSpectrumDecomposition2011}
for the bath correlation function and include the appropriate
Ishizaki--Tanimura terminator~\cite{ishizakiQuantumDynamicsSystem2005} in the
dynamics. For the state-to-state flows, we use Eqs.~\eqref{eq:flowS}
and~\eqref{eq:flowterm} which include the terminator corrections to the
bath-driven flow. In all examples, we start with an initial density matrix which
can be represented in a system-bath separable form $\rho(0) = \tilde\rho(0)
\otimes \frac{\exp\left(-\beta H_\text{bath}\right)}{Z_\text{bath}}$.

\subsection{Excitonic Dimer}\label{sub:excitonic_dimer}

We begin with an excitonic system described by the Hamiltonian
\begin{align}
    H_0 = \sum_j\epsilon_j\dyad{j}+\sum_{j<k}h_{jk}\left(\dyad{j}{k}+\dyad{k}{j}\right),
    \label{eq:sysH}
\end{align}
where $\ket{j}$ denotes the state in which the $j$th monomer is excited. We
consider a dimer of identical monomers, with site energies
$\epsilon_j=\epsilon=\SI{0}{\per\cm}$ and intermonomer coupling
$h_{12}=h_{21}=h=\SI{200}{\per\cm}$. Each monomer is coupled through the
system--bath coupling operator $S_b\equiv S_j=\dyad{j}$ to an independent but
identical bath characterized by a Drude--Lorentz spectral density,
\begin{align}
    J(\omega) &= \frac{2\lambda\gamma\omega}{\omega^2+\gamma^2},
    \label{eq:spectraldensity}
\end{align}
with reorganization energy $\lambda=\SI{150}{\per\cm}$ and cutoff frequency
$\gamma=\SI{200}{\per\cm}$. The bath temperature is set to
$T=\SI{300}{\kelvin}$.

We perform the state-to-state analysis in the site basis,
$\{\ket{j}\}\equiv\{\ket{1},\ket{2}\}$, and in the excitonic eigenbasis of
$H_0$, $\{\ket{\alpha}\}\equiv\{\ket{+},\ket{-}\}$, where
\begin{align}
\ket{+} &= \frac{\ket{1}+\ket{2}}{\sqrt{2}}, \quad \epsilon_+ = \SI{200}{\per\cm},\nonumber\\
\ket{-} &= \frac{\ket{1}-\ket{2}}{\sqrt{2}}, \quad \epsilon_- = \SI{-200}{\per\cm}.
\label{eq:excitonic_states}
\end{align}

\begin{figure}
    \centering
    \subfloat[Population dynamics in the site basis $\{\ket{j}\}$]{\includegraphics{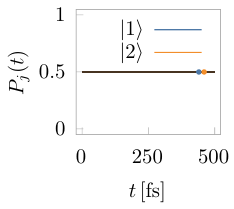}}
    \quad
    \subfloat[Population dynamics in the excitonic basis $\{\ket{\alpha}\}$]{\includegraphics{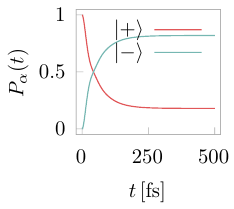}}
    \caption{Population dynamics for the excitonic dimer initialized at $\tilde\rho(0)=\dyad{+}$. Black indicates multiple overlapping curves with discs of corresponding colors.}
    \label{fig:pop_dimer_bright}
\end{figure}

The corresponding population dynamics for $\tilde\rho(0)=\dyad{+}$ are shown in
Fig.~\ref{fig:pop_dimer_bright}. The results are converged for a $\SI{1}{\fs}$
timestep with three Pad\'e poles at a maximum hierarchy tier of five. In the
site basis, the two monomers maintain identical, constant populations throughout
the evolution, owing to the symmetry of the system and the initial preparation.
Consequently, all state-to-state flows between the sites vanish. The picture is
quite different in the excitonic basis, where the populations evolve
continuously as the system relaxes towards its thermal reduced state,
$\tilde\rho_{\mathrm{thermal}} = \Tr_{\mathrm{bath}}\left[e^{-\beta H}/Z\right]$,
with $H$ denoting the total Hamiltonian [Eq.~\eqref{eq:totalH}], $Z$ the
partition function, and $\beta$ the inverse temperature. While there are no net
state-to-state flows in the site basis, there are clearly nonzero flows in the
excitonic basis, accompanying the redistribution of population between $\ket{+}$
and $\ket{-}$. Resolving these excitonic-basis flows is precisely what the
generalized formalism enables, since the bath coupling operators $S_j =
\dyad{j}$ are not diagonal in this basis and the original state-to-state
expression, Eq.~\eqref{eq:statetostate}, does not apply.

\begin{figure}
    \centering
    \subfloat[Flows into the $\ket{+}$ state]{\includegraphics{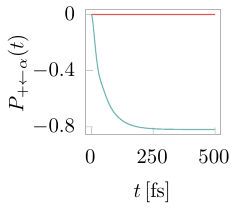}}
    \quad
    \subfloat[Flows into the $\ket{-}$ state]{\includegraphics{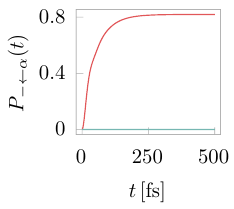}}
    \caption{State-to-state flows for the excitonic dimer initialized at $\tilde\rho(0)=\dyad{+}$. Red: $P_{*\leftarrow +}(t)$ and Teal: $P_{*\leftarrow -}(t)$.}
    \label{fig:flows_dimer_bright}
\end{figure}

The resulting state-to-state flows, shown in Fig.~\ref{fig:flows_dimer_bright},
reveal the transfer pathway $\ket{+}\rightarrow\ket{-}$. Furthermore, since the
excitonic basis diagonalizes $H_0$, the system-mediated contribution to this
inter-state flow vanishes, as discussed in Sec.~\ref{sec:method}. The observed
transfer is therefore entirely mediated by the system--bath interactions.

However, this is a particularly simple case: for any two-level system that
conserves particle number, the cumulative net flow into either state is simply
equal to the population lost by the other. In the present case, for instance,
$P_{-\leftarrow +}(t)=P_+(0)-P_+(t)$. Let us now make the system more
interesting by coupling the dimer to a cavity mode, thereby forming a
polaritonic dimer.

\subsection{Polaritonic Dimer}\label{sub:polaritonic_dimer}

We construct the polaritonic dimer by coupling the excitonic dimer defined using Eq.~\eqref{eq:sysH} to a cavity mode $\ket{c}$ through the Tavis--Cummings model~\cite{sunTavisCummings2022}:
\begin{align}
    H_0'&=H_0+\hbar\omega_c\dyad{c}+\sum_j\Omega\left(\dyad{j}{c}+\dyad{c}{j}\right).
    \label{eq:polaritonic_dimer}
\end{align}
The cavity is resonant with the bright excitonic state $\ket{B}\equiv\ket{+}$, $\hbar\omega_c=\epsilon_+=\SI{200}{\per\cm}$, and the coupling strength is set to $\Omega=\SI{100}{\per\cm}$. The cavity mode is not coupled directly to any bath. We take the temperature to be $T=\SI{300}{\kelvin}$ and initialize the system in the cavity state, $\tilde\rho(0)=\dyad{c}$.

\begin{figure}
    \centering
    \subfloat[States and their couplings in the site basis]{\includegraphics[width=1.4in,height=1.56in]{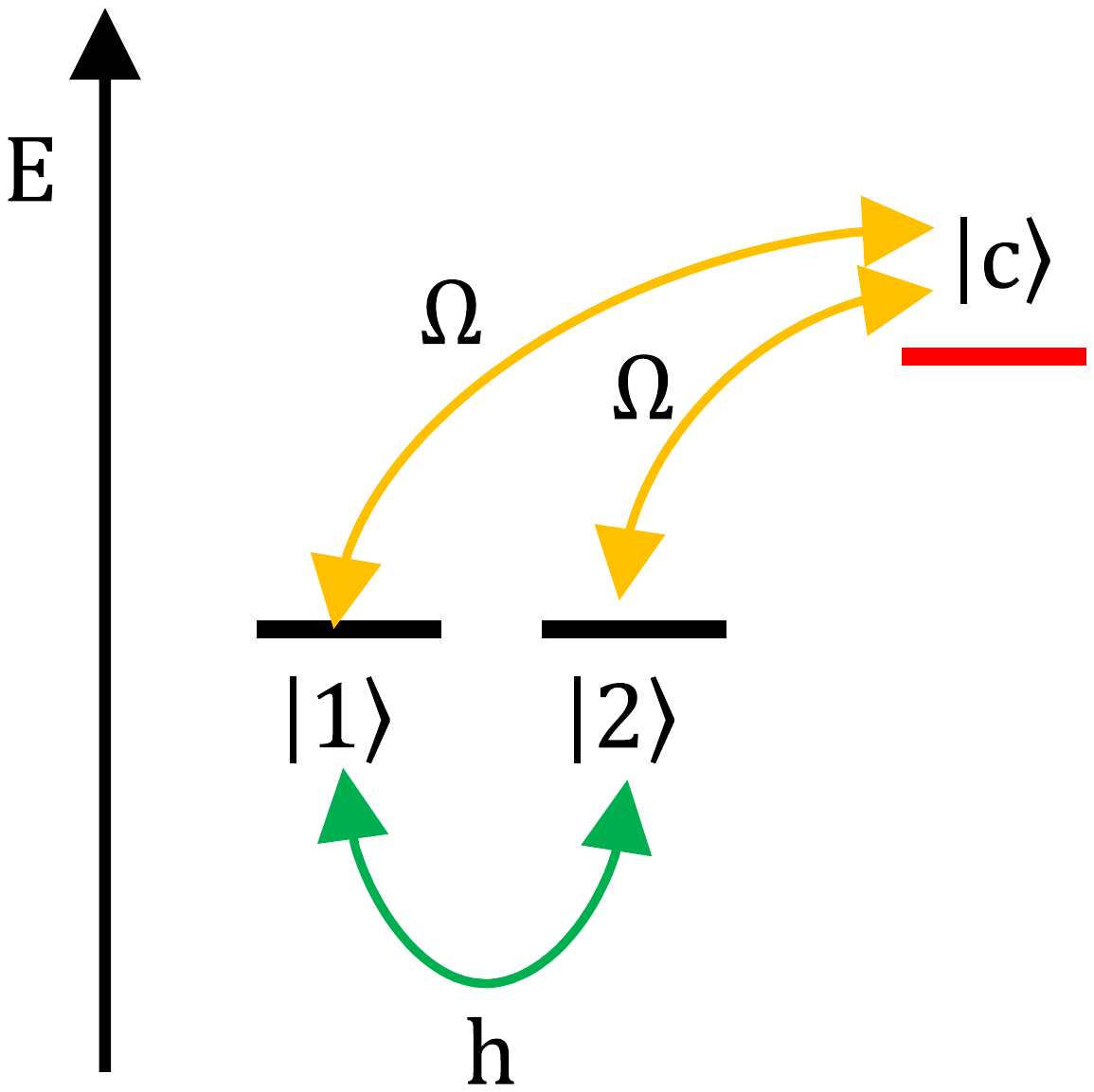}}
    \quad
    \subfloat[States in the exciton-cavity and the polaritonic bases]{\includegraphics[width=1.4in,height=1.56in]{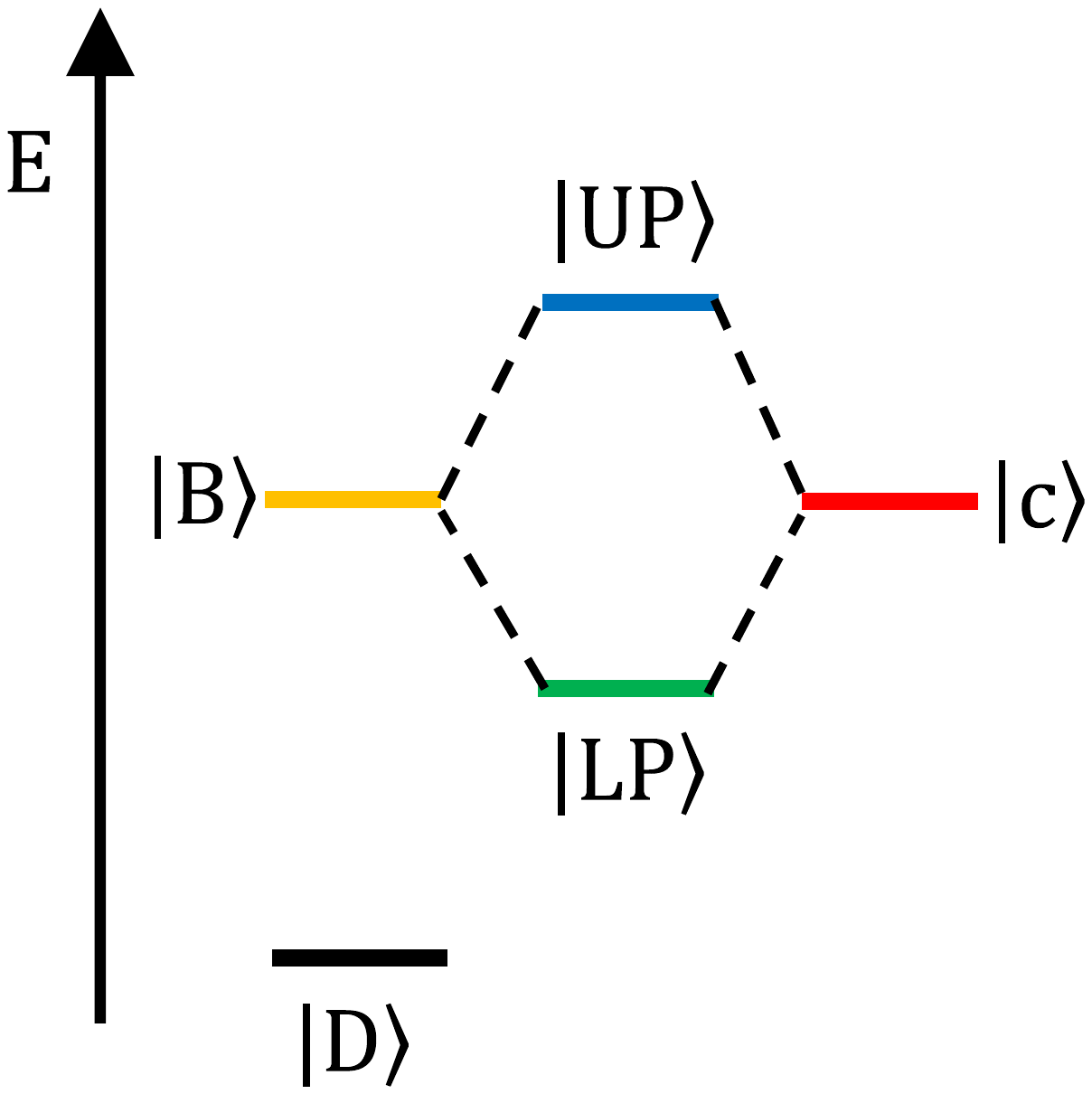}}

    \caption{Schematic depiction of the states and their energy ordering in the polaritonic dimer.}
    \label{fig:energyordering_polaritonic_dimer}
\end{figure}

We analyse the dynamics in three bases: the site basis $\{\ket{j}\}\equiv\{\ket{1},\ket{2},\ket{c}\}$, the exciton--cavity basis $\{\ket{X}\}\equiv\{\ket{+},\ket{-},\ket{c}\}$, and the polaritonic basis $\{\ket{E}\}\equiv\{\ket{D},\ket{LP},\ket{UP}\}$. Here, $\ket{+}$ and $\ket{-}$ are the excitonic states defined in Eq.~\eqref{eq:excitonic_states}, while the polaritonic states are
\begin{align}
\ket{D} &= \frac{\ket{1}-\ket{2}}{\sqrt{2}} = \ket{-}, \quad \epsilon_D = \SI{-200}{\per\cm},\nonumber\\
\ket{LP} &= \frac{\ket{1}+\ket{2}-\sqrt{2}\ket{c}}{2} = \frac{\ket{+}-\ket{c}}{\sqrt{2}}, \quad \epsilon_{LP} = \SI{58.579}{\per\cm},\nonumber\\
\ket{UP} &= \frac{\ket{1}+\ket{2}+\sqrt{2}\ket{c}}{2} = \frac{\ket{+}+\ket{c}}{\sqrt{2}}, \quad \epsilon_{UP} = \SI{341.421}{\per\cm}.
\label{eq:dimer_polaritonic_states}
\end{align}
The state $\ket{D}\equiv\ket{-}$ is dark with respect to the cavity mode, whereas the bright excitonic state $\ket{B}\equiv\ket{+}$ hybridizes with $\ket{c}$ to form $\ket{LP}$ and $\ket{UP}$. The resulting states and their energy ordering are illustrated in Fig.~\ref{fig:energyordering_polaritonic_dimer}.

\begin{figure}
    \centering
    \subfloat[Population dynamics in the site basis $\{\ket{j}\}$]{\includegraphics{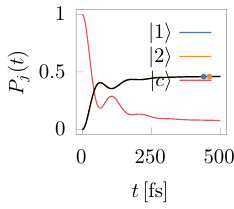}}
    \quad
    \subfloat[Flows into the $\ket{1}$ state]{\includegraphics{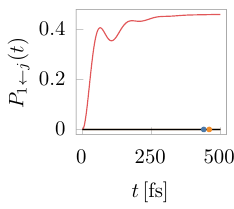}}

    ~\subfloat[Flows into the $\ket{2}$ state]{\includegraphics{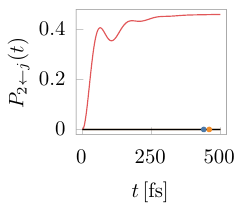}}
    \quad
    \subfloat[Flows into the $\ket{c}$ state]{\includegraphics{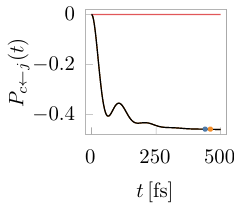}}
    \caption{Population dynamics and state-to-state flows for the polaritonic dimer initialized at $\tilde\rho(0)=\dyad{c}$ in the site basis $\{\ket{j}\}$. Blue: $P_{*\leftarrow 1}(t)$, Orange: $P_{*\leftarrow 2}(t)$, and Red: $P_{*\leftarrow c}(t)$. Black indicates multiple overlapping curves with discs of corresponding colors.}
    \label{fig:popflows_dimer_polariton}
\end{figure}

We first examine the population dynamics and state-to-state flows in the site basis $\{\ket{j}\}$, shown in Fig.~\ref{fig:popflows_dimer_polariton}. The results are converged for a $\SI{1}{\fs}$ timestep with three Pad\'e poles at a maximum hierarchy tier of four. Owing to the symmetry of the dimer and the identical coupling of the two monomers to the cavity mode, their populations evolve identically throughout the dynamics [Fig.~\ref{fig:popflows_dimer_polariton}(a)]. The corresponding flow plots [Figs.~\ref{fig:popflows_dimer_polariton}(b)--(d)] show that both monomers receive equal population from $\ket{c}$, while the net flow between $\ket{1}$ and $\ket{2}$ remains zero. This is consistent with the symmetry of the system, which precludes any net directional transfer between the two equivalent monomers. Finally, since the system--bath coupling operators are diagonal in the site basis, all inter-state flows in this basis are system-mediated. Thus, this analysis is identical to that possible with the original state-to-state formulation in Eq.~\eqref{eq:statetostate}.

\begin{figure}
    \centering
    \subfloat[Population dynamics in the exciton-cavity basis $\{\ket{X}\}$]{\includegraphics{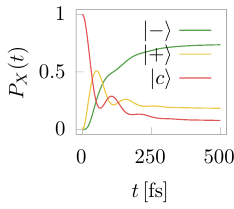}}
    \quad
    \subfloat[Flows into the $\ket{-}$ state]{\includegraphics{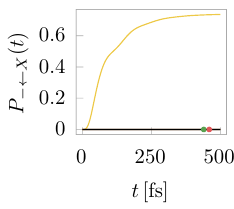}}

    ~\subfloat[Flows into the $\ket{+}$ state]{\includegraphics{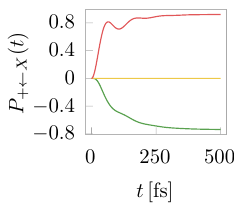}}
    \quad
    \subfloat[Flows into the $\ket{c}$ state]{\includegraphics{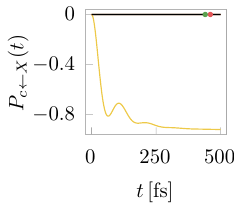}}
    \caption{Population dynamics and state-to-state flows for the polaritonic dimer initialized at $\tilde\rho(0)=\dyad{c}$ in the exciton-cavity basis $\{\ket{X}\}$. Green: $P_{*\leftarrow -}(t)$, Yellow: $P_{*\leftarrow +}(t)$, and Red: $P_{*\leftarrow c}(t)$. Black indicates multiple overlapping curves with discs of corresponding colors.}
    \label{fig:popflows_dimer_polariton_excav}
\end{figure}

Next, we consider the exciton--cavity basis $\{\ket{X}\}$. Figure~\ref{fig:popflows_dimer_polariton_excav}(a) shows that the initial cavity population is transferred to the excitonic states, with $\ket{-}$ eventually acquiring the majority of the population. The state-to-state flows [Figs.~\ref{fig:popflows_dimer_polariton_excav}(b)--(d)] reveal the sequence underlying this redistribution: $\ket{c}\rightarrow\ket{+}\rightarrow\ket{-}$. This pathway follows directly from the coupling structure of the system. The cavity couples only to the bright state $\ket{+}$, as reflected by $\mel{c}{H_0'}{+}\neq 0$ (Eq.~\eqref{eq:polaritonic_dimer}), and is not directly coupled to the baths. Consequently, population can flow out of $\ket{c}$ only into $\ket{+}$. In contrast, the dark state $\ket{-}$ has no coherent coupling to either $\ket{c}$ or $\ket{+}$, i.e., $\mel{-}{H_0'}{c}=\mel{-}{H_0'}{+}=0$ (Eq.~\eqref{eq:polaritonic_dimer}). Its coupling to $\ket{+}$ arises instead through the site-bath operators, for which $\mel{-}{S_b}{+}\neq 0$ for both site-based baths.

\begin{figure}
    \centering
    \subfloat[Flow into state $\ket{+}$ from state $\ket{c}$]{\includegraphics{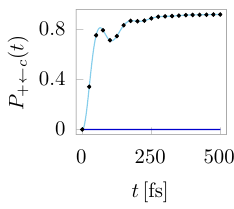}}
    \quad
    \subfloat[Flow into state $\ket{-}$ from state $\ket{+}$]{\includegraphics{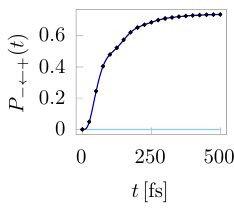}}

    \caption{System- and bath-resolved state-to-state flows, $P^{(0)}_{l \leftarrow r}(t)$ and $P^{(B)}_{l \leftarrow r}(t)=\sum_bP^{(b)}_{l \leftarrow r}(t)$, respectively, for the polaritonic dimer initialized at $\tilde\rho(0)=\dyad{c}$ in the exciton-cavity basis $\{\ket{X}\}$. Light Blue: $P^{(0)}_{l\leftarrow r}(t)$ and Dark Blue: $P^{(B)}_{l\leftarrow r}(t)$. The black dotted curve indicates the total state-to-state flow $P_{l\leftarrow r}(t)$.}
    \label{fig:sysbath_flows_dimer_polariton}
\end{figure}

We can verify this picture by resolving the flows into their system- and bath-mediated contributions using Eqs.~\eqref{eq:s2sSys} and~\eqref{eq:s2sBath}, as shown in Fig.~\ref{fig:sysbath_flows_dimer_polariton}. We see that $P_{+\leftarrow c}(t)$ is entirely system-driven, whereas $P_{-\leftarrow +}(t)$ is entirely bath-driven. As discussed in Sec.~\ref{sec:method}, these labels identify the origin of the respective flow contributions, not independent system and bath dynamics: the system-driven flow is also influenced by the baths, while the bath-driven flow depends on the system Hamiltonian. Consequently, even a bath-driven flow can be affected by changes in the system Hamiltonian, as we demonstrate next by detuning the cavity.

\begin{figure}
    \centering
    \subfloat[Population dynamics in the exciton-cavity basis $\{\ket{X}\}$]{\includegraphics{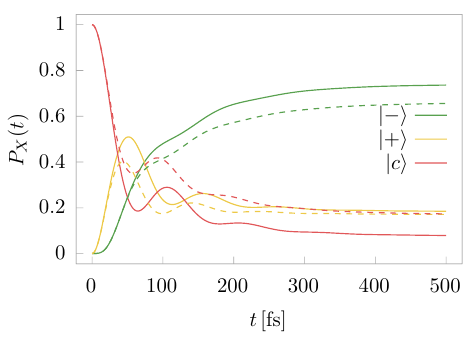}}

    ~\subfloat[Flow into state $\ket{+}$ from state $\ket{c}$]{\includegraphics{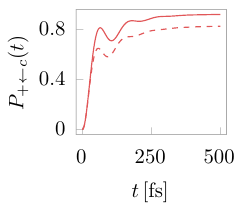}}
    \quad
    \subfloat[Flow into state $\ket{-}$ from state $\ket{+}$]{\includegraphics{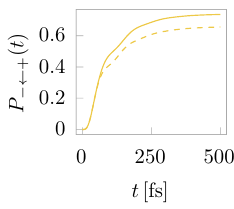}}

    \caption{Population dynamics and state-to-state flows in the polaritonic dimer as the cavity is detuned from the bright excitonic state ($\hbar\omega_c=\epsilon_+$; solid curves) to the monomer site energy ($\hbar\omega_c=\epsilon$; dashed curves).}
    \label{fig:detuning_excav}
\end{figure}

To illustrate this, we compare the dynamics and flows with a case where the cavity is resonant with the monomer excitation energy $\epsilon$, and hence detuned from the excitonic bright state $\ket{B}\equiv\ket{+}$, as shown in Fig.~\ref{fig:detuning_excav}. The results are converged for a $\SI{1}{\fs}$ timestep with three Pad\'e poles at a maximum hierarchy tier of four. As seen in Figs.~\ref{fig:detuning_excav}(b) and (c), the detuning suppresses both the flow from $\ket{c}$ to $\ket{+}$ and the subsequent bath-driven flow from $\ket{+}$ to $\ket{-}$. The latter is reduced because less population accumulates in $\ket{+}$ [Fig.~\ref{fig:detuning_excav}(a)], even though the bath coupling between $\ket{+}$ and $\ket{-}$ via $S_b$ remains unchanged.

\begin{figure}
    \centering
    \subfloat[Population dynamics in the polaritonic basis $\{\ket{E}\}$]{\includegraphics{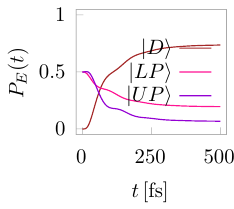}}
    \quad
    \subfloat[Flows into the $\ket{D}$ state]{\includegraphics{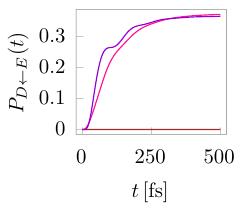}}

    ~\subfloat[Flows into the $\ket{LP}$ state]{\includegraphics{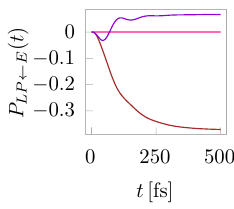}}
    \quad
    \subfloat[Flows into the $\ket{UP}$ state]{\includegraphics{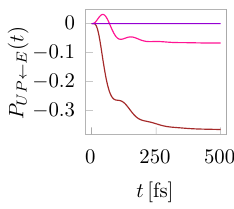}}
    \caption{Population dynamics and state-to-state flows for the polaritonic dimer initialized at $\tilde\rho(0)=\dyad{c}$ in the polaritonic basis $\{\ket{E}\}$. Brown: $P_{*\leftarrow D}(t)$, Pink: $P_{*\leftarrow LP}(t)$, and Violet: $P_{*\leftarrow UP}(t)$.}
    \label{fig:popflows_dimer_polariton_eigenbasis}
\end{figure}

Finally, we examine the dynamics in the polaritonic basis $\{\ket{E}\}$, with
the corresponding populations and state-to-state flows shown in
Fig.~\ref{fig:popflows_dimer_polariton_eigenbasis}. Since this basis
diagonalizes the system Hamiltonian $H'_0$ in Eq.~\eqref{eq:polaritonic_dimer},
all inter-state flows are bath-mediated. The initial cavity state is an equal
superposition of $\ket{LP}$ and $\ket{UP}$, so these states have equal initial
populations, while $\ket{D}$ is initially unpopulated. As shown in
Fig.~\ref{fig:popflows_dimer_polariton_eigenbasis}(a), both polaritons transfer
population to $\ket{D}$, which eventually acquires the largest population. The
corresponding flow plots [Fig.~\ref{fig:popflows_dimer_polariton_eigenbasis}(b)]
reveal two principal pathways, $\ket{UP}\rightarrow\ket{D}$ and
$\ket{LP}\rightarrow\ket{D}$, with comparable cumulative transfers.
Interestingly, although the bath-coupling matrix elements for these transitions
have equal magnitudes,
$\left|\mel{D}{S_b}{LP}\right|=\left|\mel{D}{S_b}{UP}\right|=\frac{1}{2\sqrt{2}}$ for all $b$,
their different energy gaps result in distinct bath-induced relaxation dynamics
and hence different temporal profiles.

In contrast, direct transfer between $\ket{LP}$ and $\ket{UP}$ is relatively
weak [Figs.~\ref{fig:popflows_dimer_polariton_eigenbasis}(c) and (d)]. The net
flow initially proceeds from $\ket{LP}$ to $\ket{UP}$, but subsequently
reverses, proceeding from $\ket{UP}$ to $\ket{LP}$, the energetically downhill
direction. This initial reversal reflects the non-equilibrium dynamics following
the initial preparation. Overall, the dominant redistribution is from the two
initially populated polaritons into $\ket{D}$. Although $\ket{D}$ has no
photonic component, it acquires population through bath-mediated transfers from
$\ket{LP}$ and $\ket{UP}$, whose excitonic components provide the connection to
the monomer baths.

\subsection{Polaritonic Trimer}\label{sub:polaritonic_trimer}

\begin{figure}
    \centering
    \subfloat[States of the H-type polaritonic trimer]{\includegraphics[width=1.4in,height=1.56in]{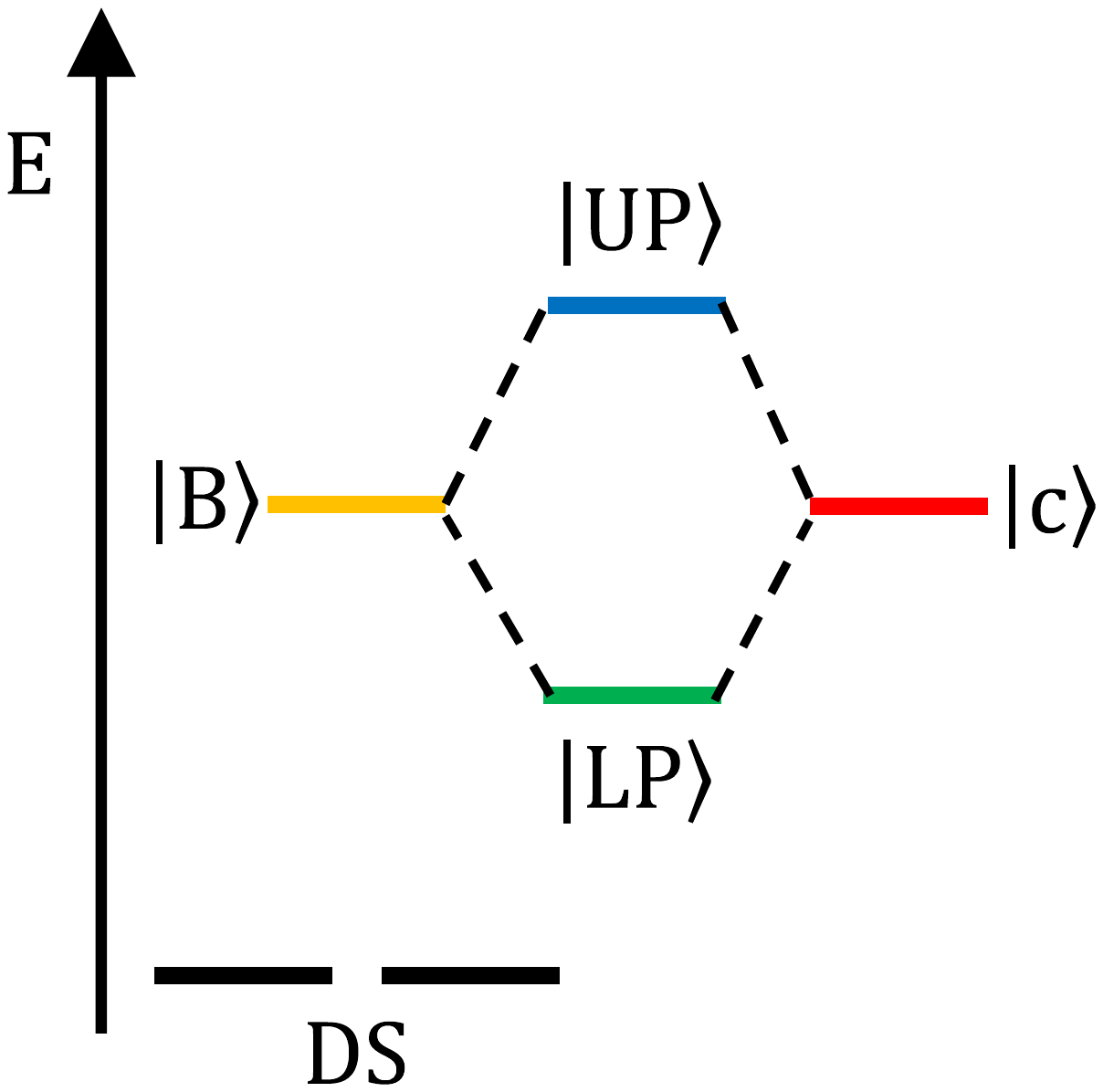}}
    \quad
    \subfloat[States of the J-type polaritonic trimer]{\includegraphics[width=1.4in,height=1.56in]{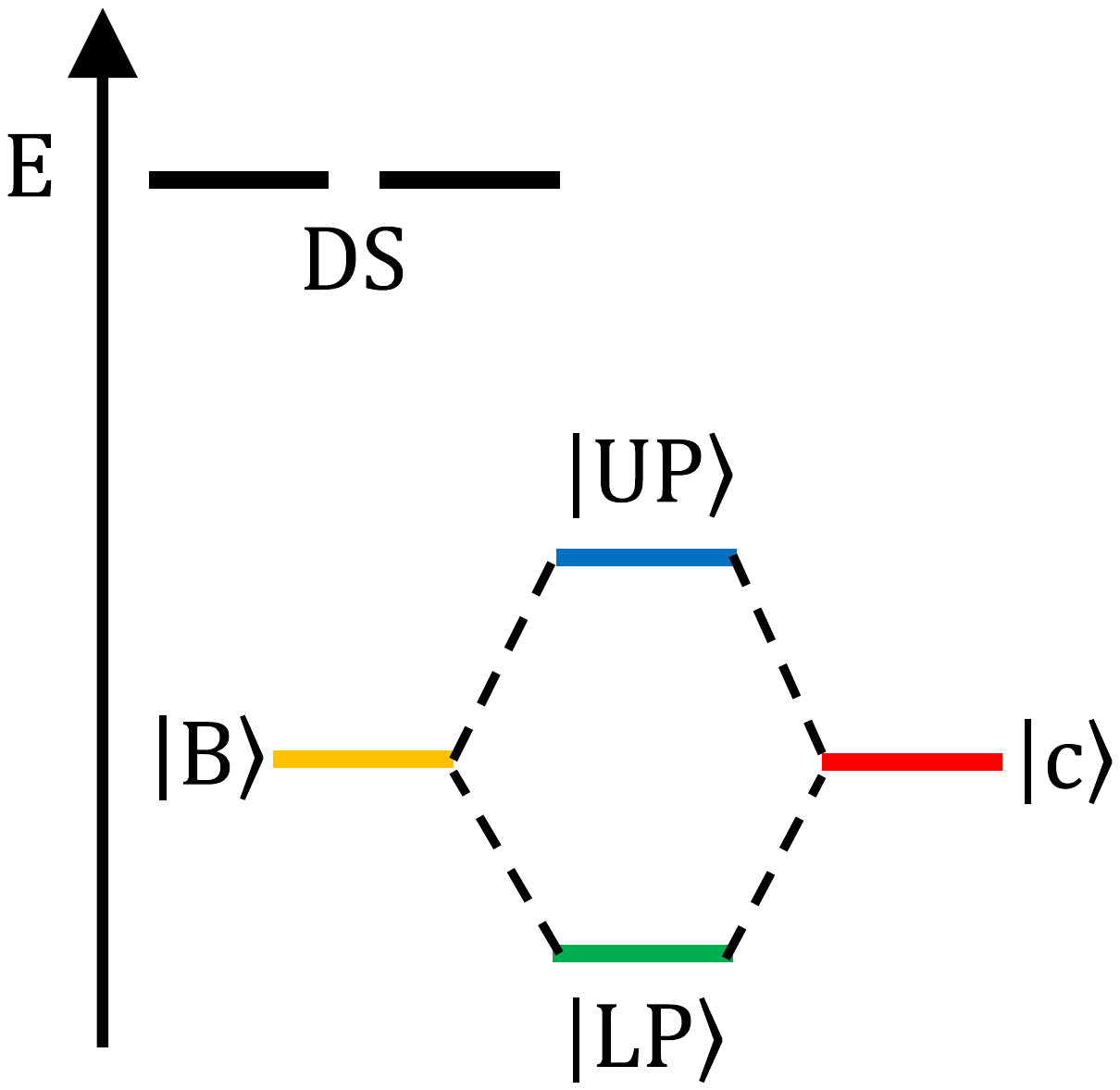}}

    \caption{Schematic depiction of the states and their energy ordering in the polaritonic trimer both in the exciton-cavity basis and the polariton basis.}
    \label{fig:energyordering_polaritonic_trimer}
\end{figure}

Having established our method and its various facets through the preceding
examples, we now apply it to a polaritonic trimer, analysing the role of bath
reorganization energy and the differences in transport dynamics between H- and
J-type aggregates. We consider three identical monomers in a fully connected
geometry, with equal intermolecular couplings $h_{jk}=h=\SI{200}{\per\cm}$ for
the H-type aggregate and $h_{jk}=-h=\SI{-200}{\per\cm}$ for the J-type aggregate
($j\neq k$), using Eq.~\eqref{eq:sysH}. The trimer is coupled to a cavity mode
through the Tavis--Cummings model in Eq.~\eqref{eq:polaritonic_dimer}, with the
same coupling strength $\Omega=\SI{100}{\per\cm}$ for each monomer. The
excitonic bright state $\ket{B}\equiv\ket{+} =
(\ket{1}+\ket{2}+\ket{3})/\sqrt{3}$ has energy $\epsilon_+ = \SI{400}{\per\cm}$
for the H-type aggregate and $\epsilon_+ = \SI{-400}{\per\cm}$ for the J-type
aggregate. In each case, the cavity is resonant with the corresponding bright
excitonic state, $\hbar\omega_c = \epsilon_+$, as illustrated in
Fig.~\ref{fig:energyordering_polaritonic_trimer}. Each monomer is coupled
through its system--bath coupling operator $S_b\equiv S_j=\dyad{j}$ to an
independent but identical bath characterized by a Drude--Lorentz spectral
density. We take the bath temperature to be $T=\SI{300}{\kelvin}$ and the
Drude--Lorentz cutoff frequency to be $\gamma=\SI{200}{\per\cm}$. The cavity
mode is not directly coupled to any bath.

The polaritonic basis $\{\ket{E}\}$, which is defined to be the eigenbasis of $H'_0$, consists of the following four states:
\begin{align}
\ket{D_1} &= \frac{\ket{1}-\ket{2}}{\sqrt{2}},\nonumber\\
\ket{D_2} &= \frac{\ket{1}+\ket{2}-2\ket{3}}{\sqrt{6}},\nonumber\\
\ket{LP} &=
\frac{\ket{1}+\ket{2}+\ket{3}-\sqrt{3}\ket{c}}{\sqrt{6}},\\
\ket{UP} &=
\frac{\ket{1}+\ket{2}+\ket{3}+\sqrt{3}\ket{c}}{\sqrt{6}}.
\end{align}
The corresponding energies and energy differences for the two aggregates are listed in Table~\ref{tab:polaritonic_trimer_energies_gaps}, and their ordering is depicted in Fig.~\ref{fig:energyordering_polaritonic_trimer}. The two degenerate states $\ket{D_1}$ and $\ket{D_2}$ span the dark-state manifold $DS$. Since the choice of orthonormal states within this degenerate manifold is not unique, we consider its total population, $P_{DS}(t)=P_{D_1}(t)+P_{D_2}(t)$, and the total flow into it from a state $\ket{E}$, $P_{DS\leftarrow E}(t)=P_{D_1\leftarrow E}(t)+P_{D_2\leftarrow E}(t)$.

\begin{table}
    \centering
    \caption{Energies of the polaritonic states and energy differences for the H- and J-type polaritonic trimers. All values are in $\mathrm{cm}^{-1}$.}
    \label{tab:polaritonic_trimer_energies_gaps}
    \begin{tabular}{lrr}
        \hline\hline
        Quantity & H-type & J-type \\
        \hline
        $\epsilon_{D_1}$ & $-200$ & $200$ \\
        $\epsilon_{D_2}$ & $-200$ & $200$ \\
        $\epsilon_{LP}$ & $226.79$ & $-573.21$ \\
        $\epsilon_{UP}$ & $573.21$ & $-226.79$ \\
        \hline
        $\epsilon_{UP}-\epsilon_{DS}$ & $773.21$ & $-426.79$ \\
        $\epsilon_{UP}-\epsilon_{LP}$ & $346.41$ & $346.41$ \\
        $\epsilon_{LP}-\epsilon_{DS}$ & $426.79$ & $-773.21$ \\
        \hline\hline
    \end{tabular}
\end{table}

\begin{figure}
    \centering
    \subfloat[Population dynamics in the polaritonic basis $\{\ket{E}\}$]{\includegraphics{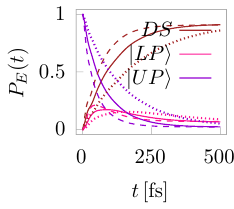}}
    \quad
    \subfloat[Flows from $\ket{UP}$ to $DS$]{\includegraphics{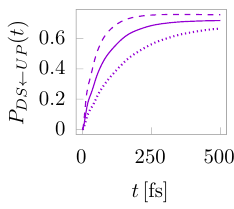}}

    ~\subfloat[Flows between $DS$ and $\ket{LP}$]{\includegraphics{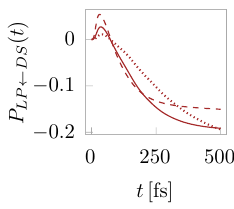}}
    \quad
    \subfloat[Flows between $\ket{LP}$ and $\ket{UP}$]{\includegraphics{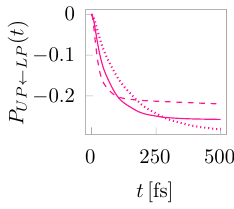}}
    \caption{Population dynamics and state-to-state flows for the H-type polaritonic trimer initialized in $\tilde\rho(0)=\dyad{UP}$, shown in the polaritonic basis $\{\ket{E}\}$ for different bath reorganization energies: $0.5\lambda_0$ (dotted), $\lambda_0$ (solid), and $2\lambda_0$ (dashed), with $\lambda_0=\SI{150}{\per\cm}$.}
    \label{fig:popflows_lambda_trimer_polariton_eigenbasis}
\end{figure}

We first examine the role of bath reorganization energy by initializing the
H-type polaritonic trimer in $\ket{UP}$, with $\tilde\rho(0)=\dyad{UP}$.
Figure~\ref{fig:popflows_lambda_trimer_polariton_eigenbasis} shows the
corresponding population dynamics and state-to-state flows for
$\lambda=0.5\lambda_0$, $\lambda_0$, and $2\lambda_0$, where
$\lambda_0=\SI{150}{\per\cm}$. The results are converged for a $\SI{1}{\fs}$ timestep with three Pad\'e poles at a maximum hierarchy tier of four. Since the polaritonic basis diagonalizes $H'_0$ (Eq.~\eqref{eq:polaritonic_dimer}),
all inter-state flows are bath-mediated. Furthermore, the cavity has no direct
bath coupling, so if one were to think of an arbitrary polaritonic state as a
superposition of excitonic and cavity components, it is the excitonic components
that effectively mediate the coupling through their interactions with the
bath modes. Therefore, transitions involving the polaritonic states arise
through these excitonic components. The dynamics at the different reorganization energies is shown in Fig.~\ref{fig:popflows_lambda_trimer_polariton_eigenbasis}~(a), which are consistent with this very simple physical picture. Increasing the reorganization energy speeds up the population transfer between the polaritonic states.

The flows at different reorganization energies are shown in
Fig.~\ref{fig:popflows_lambda_trimer_polariton_eigenbasis}~(b)--(d). At all
reorganization energies, $\lambda$, they reveal two principal pathways:
$\ket{UP}\rightarrow DS$ and $\ket{UP}\rightarrow\ket{LP}\rightarrow DS$, of
which the former is the major route. However, one sees that the rates of
population flow along any given channel is dependent upon the reorganization
energy. Since all couplings between the polaritonic states are bath-mediated,
the reorganization energy can be taken to be related to the strength of the
direct coupling. Therefore, we see that all the pairwise flows
[Figs.~\ref{fig:popflows_lambda_trimer_polariton_eigenbasis}~(b)--(d)] speed up
as the reorganization energy $\lambda$ is increased. The more complicated,
emergent property is the long time asymptotic amount of transfer, which is a
result of an interplay between the system Hamiltonian and the couplings with the
baths.

\begin{figure}
    \centering
    \subfloat[Population dynamics in the polaritonic basis $\{\ket{E}\}$]{\includegraphics{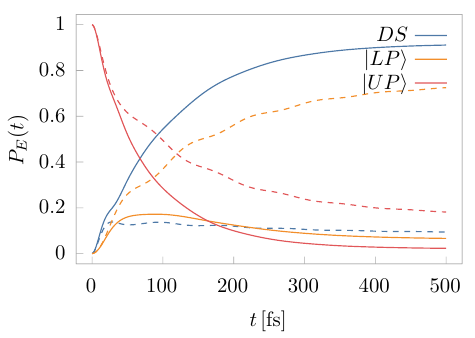}}

    \subfloat[State-to-state flows in the polaritonic trimer]{\includegraphics{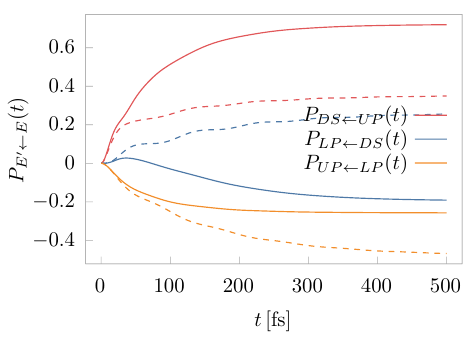}}

    \caption{Population dynamics and state-to-state flows for the bright-resonant H-type (solid) and J-type (dashed) polaritonic trimers. In both cases, the cavity is resonant with the corresponding bright excitonic state ($\hbar\omega_c=\epsilon_+$), and the system is initialized in its respective upper polaritonic state.}
    \label{fig:HJ_bright_polaritonic_trimer}
\end{figure}

A qualitative understanding of the relative strengths of the flows between the
different states for a fixed reorganization energy can be gained by comparing
the system--bath coupling matrix elements between the polaritonic states.
Summing the squared matrix elements over the three independent site baths and
the two dark states gives $\sum_{d=1}^2\sum_b|\mel{D_d}{S_b}{UP}|^2=1/3$,
whereas the corresponding sum for the $\ket{UP}$--$\ket{LP}$ transition is
$\sum_b|\mel{LP}{S_b}{UP}|^2=1/12$. Thus, in a qualitative manner, the combined
coupling of $\ket{UP}$ to the dark-state manifold is stronger, providing a basis
for the substantial direct transfer into $DS$. This is the reason behind the
direct transfer pathway being dominant over the sequential pathway.

Furthermore, these calculated flows reflect the full non-equilibrium dynamics.
Notice in Fig.~\ref{fig:popflows_lambda_trimer_polariton_eigenbasis}~(c) that
the direction of flow is initially from $DS\rightarrow\ket{LP}$, but very soon
reverses to become $\ket{LP}\rightarrow DS$. Purely from the energetics in
Fig.~\ref{fig:energyordering_polaritonic_trimer}~(a), the $\ket{LP}\rightarrow
DS$ flow is energetically downhill and naturally to be expected. The initially
reversed flow is a result of the non-equilibrium dynamics and the transients
that it sets up.

Finally, we compare the transport dynamics of the H- and J-type polaritonic
trimers. Figure~\ref{fig:energyordering_polaritonic_trimer} shows a
rearrangement of the energy-ordering of the states between the H-type aggregate
considered till now, and the J-type trimer. This change of energetics has
profound implications on the dynamics and the transport pathways activated.
Figure~\ref{fig:HJ_bright_polaritonic_trimer} shows a comparison of the
population dynamics and state-to-state flows for identical bath parameters, with
each system initialized in its respective $\ket{UP}$. (The results are converged
for a $\SI{1}{\fs}$ timestep with three Pad\'e poles at a maximum hierarchy tier
of four.) The two systems have identical polaritonic eigenstates and hence
identical excitonic compositions and bath-induced coupling matrix elements. The
long-time dynamics is governed purely by the energetics leading to a population
accumulation on the $\ket{LP}$ for the J-type aggregate as opposed to the $DS$
in the H-type systems. In the current case, there are, once again, two competing
pathways: a direct one $\ket{UP}\rightarrow\ket{LP}$ and a sequential one via
the $DS$. Similar to the H-type aggregate, the direct one is the major pathway.
However, the $\ket{UP}\rightarrow DS$ transfer, which was energetically downhill
in case of H-type aggregate, is now energetically uphill. Various other aspects
of the flows can be read directly from the pairwise flows.

\section{Conclusion}\label{sec:conclusion}

Over the past few years coherence maps~\cite{daniCoherenceMapsFlow2023} and
state-to-state transport analysis
methods~\cite{boseImpactSolventStatetoState2023, daniCoherenceMapsFlow2023,
boseImpactSpatialInhomogeneity2023, sharmaNonHermitianStatetoStateAnalysis2025,
sharmaRoutesTransportPath2026} have emerged as an important approach for
understanding the details of transport pathways. However despite several
developments done by our group which generalized the state-to-state framework to
include empirical phenomena~\cite{sharmaNonHermitianStatetoStateAnalysis2025,
sharmaRoutesTransportPath2026} that substantially increased the scope of
applicability, its validity has been limited only to bases that simultaneously
diagonalized all the system-bath interactions operators. If the system-bath
interaction operators are not diagonal in the basis used, then the existing
state-to-state methods fail. In the current manuscript we have developed a new
state-to-state approach that goes beyond this limitation.

This generalized state-to-state transport analysis framework is developed within
the Hierarchical Equations of Motion (HEOM) formalism by exploiting the
structure of the hierarchy, noting specifically that the derivative of the
populations are linked only to the reduced density matrix and the first-tier
auxiliary density operators (ADOs). This structure allows the population
dynamics to be decomposed into pairwise state-to-state flows. For each pairwise
flow, we define separate contributions from the system Hamiltonian and the
system–bath interactions. Importantly, this decomposition can be performed in an
arbitrary orthonormal basis, allowing transport pathways to be examined in
representations that are not restricted to the basis which diagonalizes the
system-bath coupling operator as was the case in earlier developments of the
state-to-state transport analysis framework. The formulation also provides a
means of resolving the contributions of individual system–bath coupling channels
to the overall population flow.

We have illustrated the capabilities of this approach through a series of
excitonic and polaritonic models. The excitonic dimer demonstrates that
nontrivial state-to-state transport can be revealed in one basis even when the
populations remain stationary in another. We demonstrate this in the particular
instance where symmetry between the sites and the initial condition restricts
the inter-site flow, but there is a flow between the excitonic states. The
polaritonic dimer further illustrates how the choice of basis can expose
distinct transport mechanisms, including a sequential transfer from the cavity
state to the bright exciton and subsequently to the dark exciton. Furthermore,
the polaritonic trimer extends this analysis to a system with a degenerate
dark-state manifold, revealing transport pathways through dark states and
allowing us to examine how these pathways respond to changes in the system–bath
interaction strength. In particular, the decomposition of flows into system and
bath contributions helps identify the physical origin of the different transfer
pathways.

With the current approach enabling an exploration of routes of transport in
arbitrary basis, we obviously have a way of probing the transport pathways in
the system eigenbasis. Historically this has been done both theoretically and
experimentally using the time-evolution of the off-diagonal peaks of 2D
electronic spectroscopy. However, notice that theoretically such a treatment
necessitates the use of the second excitation manifold. Our method works only in
the single excitation manifold and enables capture of effects of the
non-equilibrium initial condition. The fundamental questions that arise are
about the relation between these two approaches and the regimes that they do
agree in. In the future, a thorough comparison between these two approaches
would be done, both analytically and numerically. We hope to shed some light on
such connections. The current method promises to provide an independent
theoretical approach to understanding routes in the system eigenbasis.

Overall, the present formulation generalizes the state-to-state transport
analysis to arbitrary bases within the HEOM framework, making it possible to
investigate population-flow pathways beyond the information contained in reduced
density matrix populations alone. Its applicability in arbitrary bases, together
with the separation of system and bath contributions, offers a versatile tool
for studying transport in complex open quantum systems, including excitonic
aggregates and light–matter coupled systems.

\bibliography{references}
\end{document}